\documentclass[letterpaper]{article}

\usepackage[T1]{fontenc}

\usepackage{geometry}
\usepackage{setspace}
\usepackage{indentfirst}

\usepackage{achemso}
\setkeys{acs}{articletitle = true}

\usepackage{graphicx}
\usepackage{float}
\usepackage{caption}
\usepackage{subcaption}
\newfloat{scheme}{htbp}{los}
\floatname{scheme}{Scheme}
\floatname{chart}{Chart}
\newfloat{graph}{htbp}{loh}

\usepackage[version = 4]{mhchem} 
\usepackage{amsmath}
\usepackage{booktabs}
\usepackage{multicol}

\usepackage{authblk}
\author[1]{Gabriel H. Perin}
\author[2,3]{Danilo P. Kuritza}
\author[2]{Jos\'e E. Padilha}
\author[1]{Renato B. Pontes*}
\affil[1]{Instituto de F\'isica, Universidade Federal de Goi\'as, Campus Samambaia, 74690-900, Goi\^ania, GO, Brazil}
\affil[2]{Campus Avan\c cado Jandaia do Sul, Universidade Federal do Paran\'a, 86900-000, Jandaia do Sul, PR, Brazil.}
\affil[3]{Departamento de F\'isica, Universidade Estadual de Maring\'a, 87020-900, Maring\'a, PR, Brazil.}

\title{Electric-Field Control of Band Alignment in Graphene–Bilayer Silica Heterostructures}
\date{*E-mail: pontes@ufg.br}

\begin{document}

\maketitle
\begin{abstract}

We investigate the structural and electronic properties of
a van der Waals heterostructure composed of graphene and
crystalline hexagonal bilayer silica using first-principles
calculations based on hybrid density functional theory.
The equilibrium structure exhibits an interlayer separation
of approximately 3.3~\AA\ and a binding energy of
$-32$~meV per carbon atom. The constituent layers largely
preserve their characteristic electronic properties upon
contact, with graphene retaining its Dirac-like dispersion
and bilayer silica exhibiting a wide electronic gap of
approximately 7.25~eV. We demonstrate that an external
electric field applied perpendicular to the interface
provides substantial control over the relative alignment
of the electronic states. Negative fields progressively
reduce the electron injection barrier, which approaches
zero at $-10$~V\,nm$^{-1}$, indicating a nearly
barrier-free band alignment. Under positive fields, 
the relative ordering of the Fermi-referenced electron and hole
band-edge separations reverses between $+6$ and $+7$~V\,nm$^{-1}$.
The applied
field also modifies the separation between the silica-derived
band edges, revealing an electronic response beyond a
simple rigid band shift. Charge-density and Bader analyses
further reveal field-induced polarization and a
polarity-dependent electron transfer from graphene to silica.
These findings establish electrostatic control of band
alignment and injection barriers in weakly coupled
graphene--silica heterostructures, providing a distinct
perspective from the hybridization-driven electronic
behavior reported for experimentally synthesized glaphene.
\end{abstract}

\section{Introduction}
The remarkable electronic properties of graphene have stimulated extensive interest in two-dimensional (2D) materials and their potential applications in nanoscale electronic devices \cite{Novoselov2004,CastroNeto2009,MBAYACHI2021100163,Nguyen_2016}. Graphene exhibits a gapless electronic spectrum characterized by linearly dispersing bands near the Dirac points, giving rise to charge carriers with exceptionally high mobility \cite{acsnano.9b02621}. Despite these attractive properties, the absence of an intrinsic band gap limits its applicability in conventional semiconductor devices. The integration of graphene with other 2D materials provides an alternative route to engineering its electronic properties without necessarily modifying its underlying carbon network \cite{nn300996t,d0nh00255k}. In particular, van der Waals heterostructures allow materials with distinct electronic characteristics to be combined into functional interfaces, where the electronic response can be governed by band alignment, interlayer charge redistribution, and electrostatic interactions \cite{PhysRevB.97.235419,Yankowitz2019,Geim2013,Novoselov-vdw,Liu2016}.

Among insulating 2D materials, ultrathin silica has attracted considerable attention owing to its structural versatility and wide electronic band gap \cite{Loffler2010,Buechner2017_2DSilicaReview}. A particularly interesting form is hexagonal bilayer silica, consisting of two interconnected networks of corner-sharing SiO$_4$ tetrahedra that form a fully coordinated, stoichiometric SiO$_2$ sheet \cite{10.1039/c2cp41355h}. The experimental realization of crystalline bilayer silica on Ru(0001) demonstrated that this structure can be stabilized through relatively weak interactions with a supporting substrate \cite{Loffler2010}. Subsequent investigations established the structural characteristics of ultrathin silica films, including their crystalline and vitreous forms \cite{anie202002514,chem202502669,HEYDE20121}, and highlighted their potential as atomically thin insulating layers \cite{Zhong2022}. Although hexagonal bilayer silica and graphene exhibit analogous hexagonal network topologies, they possess fundamentally different bonding characteristics and electronic structures \cite{Bjorkman2013}. Whereas the low-energy electronic states of graphene originate from delocalized carbon $\pi$ orbitals, the electronic structure of bilayer silica is governed by the Si-O bonding network, resulting in a large separation between occupied and unoccupied states. The combination of these materials therefore provides an opportunity to investigate interfaces between a gapless semimetal and a wide-band-gap insulator.

The structural compatibility between graphene and ultrathin silica has motivated experimental investigations of their combined architectures. Huang et al. \cite{Huang2012} demonstrated the formation of a two-dimensional silica glass supported on graphene and established its atomic structure through high-resolution electron microscopy. Their observations revealed a network of interconnected SiO$_4$ tetrahedra without detectable covalent bonding to the graphene substrate, while first-principles calculations indicated that van der Waals interactions contribute to the stabilization of the silica layer. More recently, Iyengar et al. \cite{Iyengar2025} reported the synthesis and characterization of Graphene/SiO$_2$, a hybrid material combining graphene and two-dimensional silica glass. In contrast to conventional weakly coupled heterostructures, the reported material exhibits substantial interfacial electronic hybridization, accompanied by charge redistribution and Si–O–C interactions. These effects give rise to an electronic structure distinct from those of the isolated constituents, including a reported experimental band gap of approximately 3.6 eV. These findings highlight the importance of interfacial coupling in determining the electronic properties of graphene–silica assemblies and motivate the investigation of configurations in which the constituent electronic states remain largely preserved.

Beyond interfacial hybridization, electrostatic control provides an additional mechanism for engineering the electronic properties of 2D heterostructures. In weakly coupled systems, an electric field applied perpendicular to the layers can modify their relative electrostatic potentials and, consequently, the energetic alignment of their electronic states. Padilha et al. \cite{Padilha2015} demonstrated this mechanism in graphene/phosphorene heterostructures, showing that perpendicular electric fields can control the relative band positions, Schottky barrier heights, and carrier doping while largely preserving the characteristic electronic structures of the constituent layers. For graphene interfaced with hexagonal bilayer silica, the large insulating gap and the weak interlayer coupling provide a distinct setting in which to examine electrostatic band alignment. In particular, the response of the silica band edges relative to the graphene Fermi level determines the energetic barriers for electron and hole injection across the interface. Understanding the field dependence of these quantities is essential for establishing whether electronic control can be achieved without inducing substantial interfacial orbital hybridization.

In this work, we investigate the structural and electronic properties of a van der Waals heterostructure composed of crystalline hexagonal bilayer silica and graphene using first-principles density functional theory calculations. We show that the electronic structures of both constituents are largely preserved upon heterostructure formation, with graphene retaining its characteristic Dirac-like dispersion and bilayer silica maintaining its insulating character. We further demonstrate that an external electric field applied perpendicular to the interface modifies the relative alignment of the silica-derived electronic bands with respect to the graphene states. This field-induced shift provides a mechanism for controlling the electron and hole injection barriers and the interfacial doping behavior. Our results establish electrostatic band alignment as a means of tuning the electronic properties of crystalline graphene–silica heterostructures, providing a complementary perspective to the strong interfacial hybridization reported for experimentally synthesized Graphene/SiO$_2$.

\section{Computational Details}
We performed spin-unpolarized density functional theory calculations using the Vienna \textit{Ab initio} Simulation Package (VASP~6.5.0)~\cite{kresse1996vasp}. The electron--ion interaction was described using the projector augmented-wave method~\cite{kresse1999paw}, with C~$2s^2 2p^2$, O~$2s^2 2p^4$, and Si~$3s^2 3p^2$ states treated explicitly as valence electrons. The plane-wave kinetic-energy cutoff was 520~eV, and Gaussian smearing with a width of 0.02~eV was used for the electronic occupations. For structural relaxation, we used the Perdew--Burke--Ernzerhof (PBE) generalized gradient approximation~\cite{perdew1996pbe} with Grimme's D3 dispersion correction and zero damping~\cite{grimme2010d3}. The Brillouin zone was sampled on a $\Gamma$-centered $5 \times 5 \times 1$ mesh. The electronic convergence threshold was $10^{-8}$~eV, and conjugate-gradient relaxation proceeded until the residual force on each atom was below 0.01~eV\,\AA$^{-1}$. For the band structures, we used the HSE06 screened hybrid functional~\cite{heyd2003hse,krukau2006hse06} with 25\% short-range exact exchange, a screening parameter of 0.20~\AA$^{-1}$, and an electronic convergence threshold of $10^{-6}$~eV. The hybrid calculations combined a $\Gamma$-centered $3 \times 3 \times 1$ integration mesh with zero-weight points along the $\Gamma$--M--K--$\Gamma$ path. A dipole correction~\cite{neugebauer1992dipole} was applied along the slab normal in both the structural and electronic calculations.

We constructed the graphene/SiO$_2$ heterostructure by matching a $\sqrt{19} \times \sqrt{19}$ graphene supercell to a $2 \times 2$ supercell of two-dimensional SiO$_2$. The resulting commensurate cell contained 86 atoms (38~C, 32~O, and 16~Si), corresponding to 408 explicitly treated valence electrons. At zero field, we relaxed the atomic coordinates and both in-plane lattice vectors while holding the out-of-plane repeat distance fixed at 24.0~\AA. The relaxed in-plane lattice vectors each had a length of 10.696~\AA{} and enclosed an angle of $60^\circ$. We then calculated the HSE06 band structure of the relaxed heterostructure. To determine its response to a perpendicular electric field, we applied fields ranging from $-10$ to $+10$~V\,nm$^{-1}$. At each field, we held the zero-field lattice vectors fixed, relaxed the atomic coordinates at the PBE level, and calculated the HSE06 band structure of the resulting geometry with the field retained. We used VASPKIT~\cite{wang2021vaspkit} to generate the high-symmetry $k$-point path and VESTA~\cite{momma2011vesta} to examine the relaxed structures and the spatial distribution of the electron density. Atomic charges were obtained by integrating the electron density over Bader basins using the grid-based algorithm implemented by the Henkelman group~\cite{tang2009bader}.

\section{Results and Discussion}

\subsection{Structural Properties and Interlayer Binding}
\begin{figure}[htbp!]
    \centering
    \includegraphics[width=\linewidth]{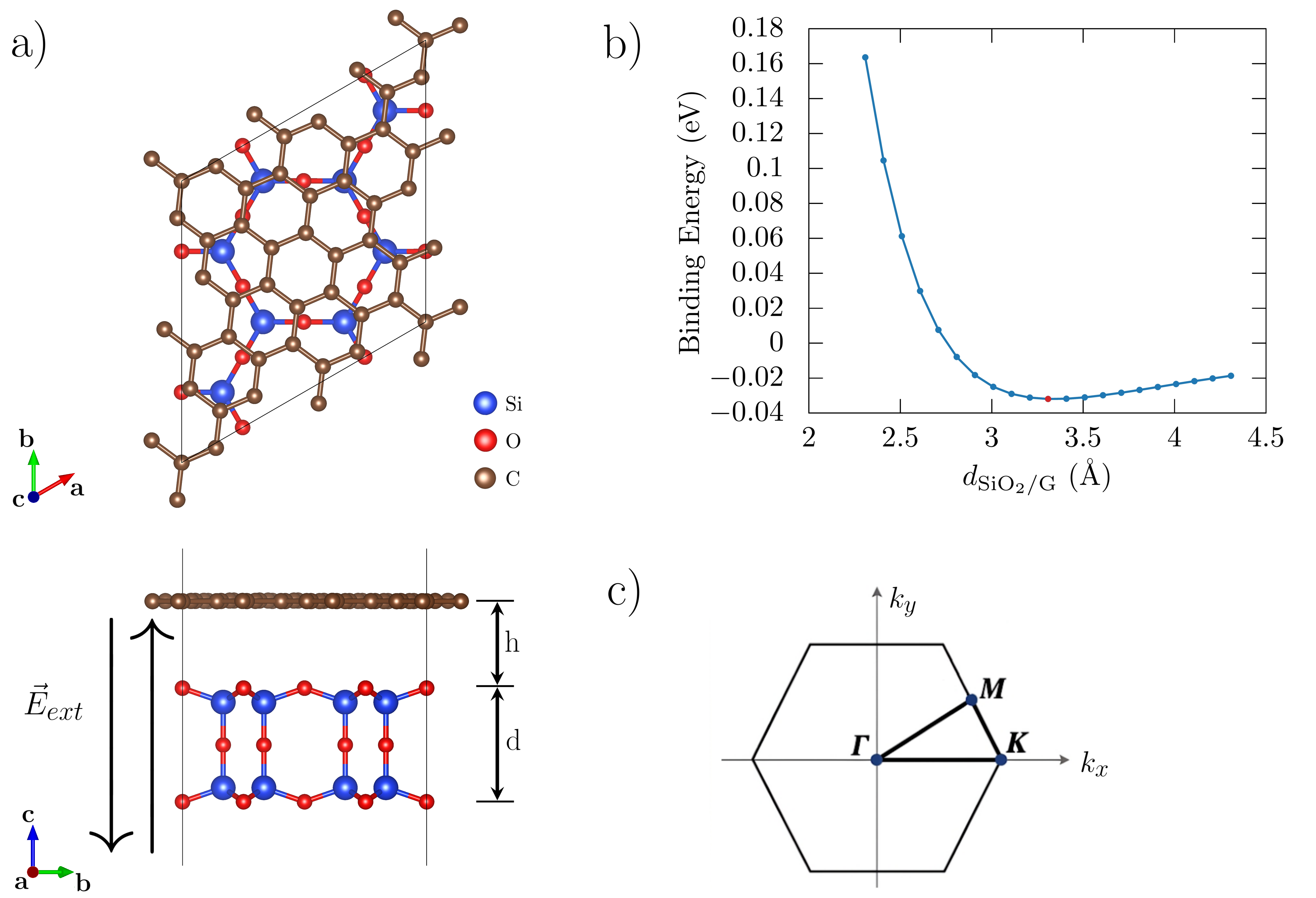}
    \caption{Atomic structure and interlayer binding of the
    graphene/SiO$_2$ heterostructure.
    (a) Top and side views of the simulation cell. C, Si,
    and O atoms are represented by brown, blue, and red
    spheres, respectively. The interlayer separation $h$
    and silica bilayer thickness $d$ are indicated in the
    side view, together with the two orientations of the
    perpendicular electric field.
    (b) Binding energy per carbon atom as a function of
    the graphene--silica separation,
    $d_{\mathrm{SiO_2/G}}=h$. The red point identifies
    the lowest energy, near $h=3.3$~\AA,
    and the connecting line serves as a guide to the eye.
    (c) Hexagonal first Brillouin zone and the
    $\Gamma$--$M$--$K$--$\Gamma$ path used in the
    band-structure calculations.}
    \label{fig:geometria}
\end{figure}
Figure~\ref{fig:geometria}(a) illustrates the optimized atomic structure of the graphene--silica heterostructure, consisting of a graphene monolayer stacked with a crystalline hexagonal silica bilayer. The silica framework comprises two interconnected networks of corner-sharing SiO$_4$ tetrahedra, forming a fully coordinated structure. The side view identifies two relevant structural parameters: the interlayer separation $h$, measured between graphene and the adjacent silica surface, and the silica bilayer thickness $d$. The equilibrium configuration exhibits $h=3.3$~\AA\ and $d=4.3$~\AA. Figure~\ref{fig:geometria}(c) also shows the hexagonal first Brillouin zone and the high-symmetry path $\Gamma$--$M$--$K$--$\Gamma$ employed in the electronic band-structure calculations.

The structural parameters of the isolated hexagonal silica
bilayer and the optimized graphene/SiO$_2$ heterostructure
are summarized in Table~\ref{tab:estrutura}, together with
available experimental data reported by Iyengar
\textit{et al.}~\cite{Iyengar2025}. The calculated silica
thickness remains unchanged at $4.3$~\AA\ upon stacking
with graphene, indicating negligible out-of-plane
deformation of the silica framework. This structural
preservation is further supported by the Si--O bond
lengths, whose average values change only from
$1.632 \pm 0.005$~\AA\ in the isolated bilayer to
$1.631 \pm 0.004$~\AA\ in the heterostructure.
Similarly, the mean Si--O--Si angle varies by only
$0.1^\circ$, from $151.5^\circ$ to $151.4^\circ$,
while its standard deviation remains essentially
unchanged at approximately $16.5^\circ$. These
results indicate that the local Si--O bonding
geometry and the distribution of bridging angles
are largely insensitive to the presence of graphene.
The small in-plane compressive strains of
$-0.57\%$ and $0.88\%$ for graphene and
silica, respectively, further indicate limited
structural deformation within the commensurate
heterostructure. Moreover, the graphene corrugation
of only $0.028$~\AA\ shows that the carbon layer
remains nearly planar. Taken together, these
results demonstrate that interlayer assembly
introduces only minor geometrical modifications
to the constituent layers.

Comparison with the experimental Graphene/SiO$_2$ structure
reveals both similarities and differences.
The calculated silica thickness of $4.3$~\AA\
agrees with the value reported by Iyengar
\textit{et al.}~\cite{Iyengar2025}, whereas the
optimized graphene--silica separation of
$3.3$~\AA\ is approximately $0.4$~\AA\
($11\%$) smaller than the interfacial spacing
of $3.7$~\AA\ extracted from their TEM
measurements. The $3.2$~\AA\ distance also
identified in the experimental TEM profile
corresponds to the separation between graphene
sheets rather than the graphene--silica interface.
Nevertheless, an interfacial separation near
$3.2$~\AA\ was also considered in the dipole-moment
analysis of Ref.~\cite{Iyengar2025}. The discrepancy
between the calculated and experimentally measured
interfacial distances may partly reflect differences
in the structural organization of the silica
networks. While the present model consists of an
ordered hexagonal bilayer, experimentally synthesized
Graphene/SiO$_2$ incorporates a vitreous silica network
with a broader distribution of local atomic
environments. The approximate treatment of
dispersion interactions may also influence the
predicted equilibrium separation. However, the
relative contributions of these effects cannot
be established from the present calculations.
Thus, although the calculated model reproduces
the silica thickness and the characteristic
interfacial length scale, structural agreement
alone does not establish equivalence between
the interfacial bonding and electronic properties
of the crystalline and experimentally synthesized
systems.

\begin{table}[htbp]
\centering
\caption{Structural parameters of isolated hexagonal
bilayer silica and the graphene/SiO$_2$
heterostructure, compared with experimental results
reported by Iyengar \textit{et al.}~\cite{Iyengar2025}.
The interfacial separation $h$ and silica thickness $d$
are defined in Fig.~\ref{fig:geometria}(a).
Bond lengths and angles are reported as mean values
with their corresponding standard deviations. 
The in-plane strains are evaluated
relative to the equilibrium lattice parameters
of the isolated constituents.
All distances are given in angstroms.}
\label{tab:estrutura}
\begin{tabular}{lccc}
\toprule
Parameter & Isolated SiO$_2$ & Graphene/SiO$_2$ & Experiment \\
\midrule
Interfacial separation, $h$ (\AA) & --- & 3.3 & 3.7 \\
Silica thickness, $d$ (\AA) & 4.3 & 4.3 & 4.3 \\
Mean Si--O bond length (\AA)
& $1.632 \pm 0.005$ & $1.631 \pm 0.004$ & --- \\
Mean Si--O--Si angle ($^\circ$)
& $151.5 \pm 16.4$ & $151.4 \pm 16.5$ & --- \\
Graphene strain, $\varepsilon_{\mathrm{G}}$ (\%)
& --- & $-0.57\%$ & --- \\
Silica strain, $\varepsilon_{\mathrm{SiO_2}}$ (\%)
& --- & $0.88\%$ & --- \\
Graphene corrugation, $\Delta z_{\mathrm{G}}$ (\AA)
& --- & 0.028 & --- \\
\bottomrule
\end{tabular}
\end{table}

The interfacial adhesion was further characterized through
the separation-dependent binding energy shown in
Fig.~\ref{fig:geometria}(b). Following the normalization
adopted by Padilha \textit{et al.}~\cite{Padilha2015},
the binding energy per carbon atom is defined as

\begin{equation}
E_{\mathrm{b}}(h)=
\frac{
E_{\mathrm{G/SiO_2}}(h)
-E_{\mathrm{G}}
-E_{\mathrm{SiO_2}}
}{N_{\mathrm{C}}},
\label{eq:binding_energy}
\end{equation}
where $E_{\mathrm{G/SiO_2}}(h)$ is the total energy of
the heterostructure at an interlayer separation $h$,
$E_{\mathrm{G}}$ and $E_{\mathrm{SiO_2}}$ are the
energies of the isolated constituents, and
$N_{\mathrm{C}}=38$ is the number of carbon atoms
in the simulation cell.

The energy profile exhibits a minimum at
$h \simeq 3.3$~\AA, with
$E_{\mathrm{b}}\simeq -32$~meV per carbon atom,
equivalent to approximately $-1.22$~eV per
simulation cell. The modest binding energy per
carbon atom, together with the negligible graphene
corrugation and the nearly unchanged Si--O bond
lengths and Si--O--Si angles, is consistent with
interfacial adhesion that does not induce appreciable
structural reconstruction of either constituent.
Although this behavior is compatible with
dispersion-mediated coupling, the binding-energy
profile does not independently establish the
relative contributions of dispersion and electronic
hybridization. In particular, the preservation of
the constituent geometries contrasts with the
stronger interfacial reconstruction associated
with experimentally synthesized Graphene/SiO$_2$
\cite{Iyengar2025}. Whether this structural
preservation is accompanied by a corresponding
retention of the electronic states is examined
in the following section.

\subsection{Electronic Structure and Band Alignment}

To examine the effect of interlayer coupling on the
electronic structure, Fig.~2 compares the band
structures of the graphene/SiO$_2$ heterostructure
and isolated hexagonal bilayer silica at zero
external electric field, together with their
vacuum-referenced energy levels. The graphene-derived
bands retain their characteristic Dirac-like
dispersion near the Fermi level, while the
silica-derived valence and conduction states
remain energetically well separated. For comparison, 
the band structure of isolated graphene 
subjected to the same in-plane compressive strain 
($-0.57\%$) was calculated (see Supporting Information), 
revealing no discernible gap at the Dirac point and 
indicating that the strain imposed by lattice matching 
does not compromise its gapless electronic character. The energy
separation between the silica band edges changes
only slightly upon heterostructure formation,
from 7.221~eV in the isolated bilayer to
7.249~eV in the combined system, corresponding
to an increase of approximately 28~meV.
This modest variation indicates that the
electronic structure of the silica framework
is only weakly perturbed by the interaction
with graphene.

The graphene Dirac point is located at
$E_D-E_{\mathrm{vac}}=-4.308$~eV, nearly
coinciding with the Fermi level at
$E_F-E_{\mathrm{vac}}=-4.309$~eV.
The corresponding conduction- and valence-band
offsets relative to the Dirac point are
2.222 and 5.027~eV, respectively.
Importantly, the silica-derived band-edge
separation does not represent the fundamental
gap of the heterostructure, since graphene
states remain present within this energy
interval. The preservation of the Dirac-like
dispersion and the nearly unchanged silica
band-edge separation suggest a relatively
weak perturbation of the constituent electronic
states, consistent with the structural
preservation and interlayer binding discussed
above.

This electronic behavior contrasts with that
reported for experimentally synthesized
glaphene by Iyengar \textit{et al.}
\cite{Iyengar2025}, where pronounced interfacial
hybridization and an experimental gap of
approximately 3.6~eV were observed.
The comparison highlights the sensitivity
of graphene--silica interfaces to the structural
arrangement of the silica network and the
resulting interfacial coupling. 
The preservation of the characteristic electronic states of both constituents indicates that their relative band alignment can be investigated without substantial interference from interfacial hybridization, allowing the effects of an external perpendicular electric field to be examined more directly.

\begin{figure}[htbp]
    \centering
    \includegraphics[width=\linewidth]{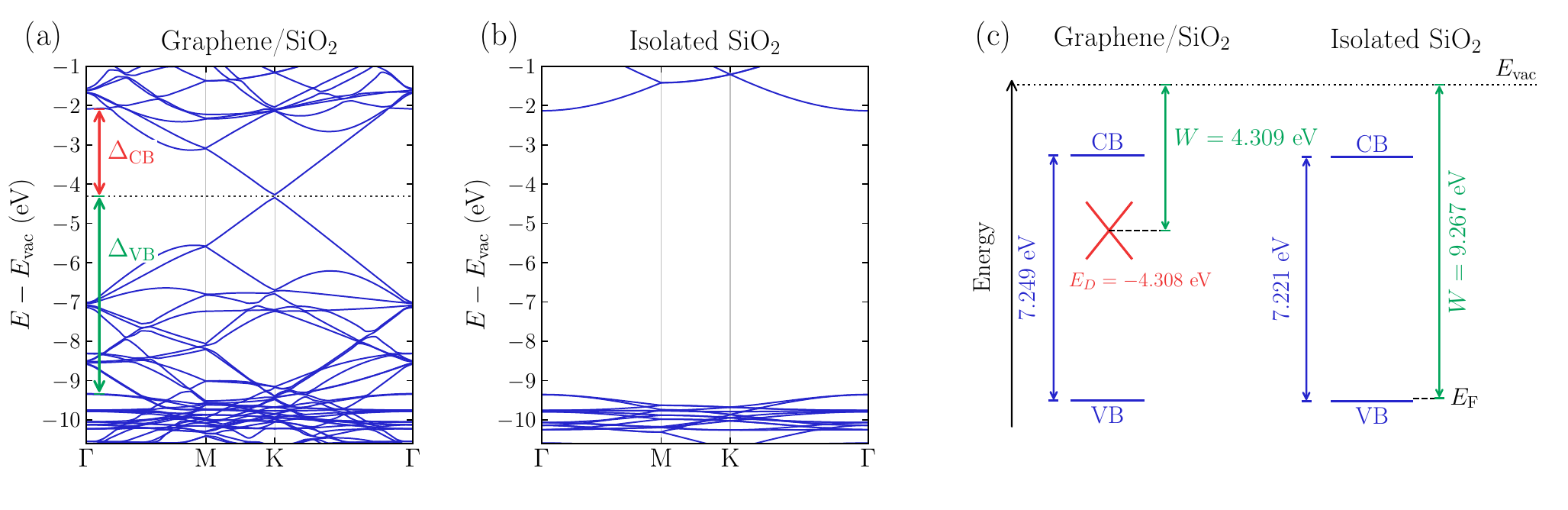}
    \caption{Zero-field band structures and vacuum-referenced energy
    alignment. (a) Graphene/SiO$_2$ and (b) isolated bilayer silica along
    $\Gamma$--$M$--$K$--$\Gamma$. (c) Energy-level diagram showing
    the silica-derived conduction-band minimum (CB) and
    valence-band maximum (VB) in Graphene/SiO$_2$ (left) and isolated silica (right).}
    \label{fig:Graphene/SiO$_2$_alignment}
\end{figure}

\begin{figure}[htbp]
    \centering
    \includegraphics[width=\linewidth]{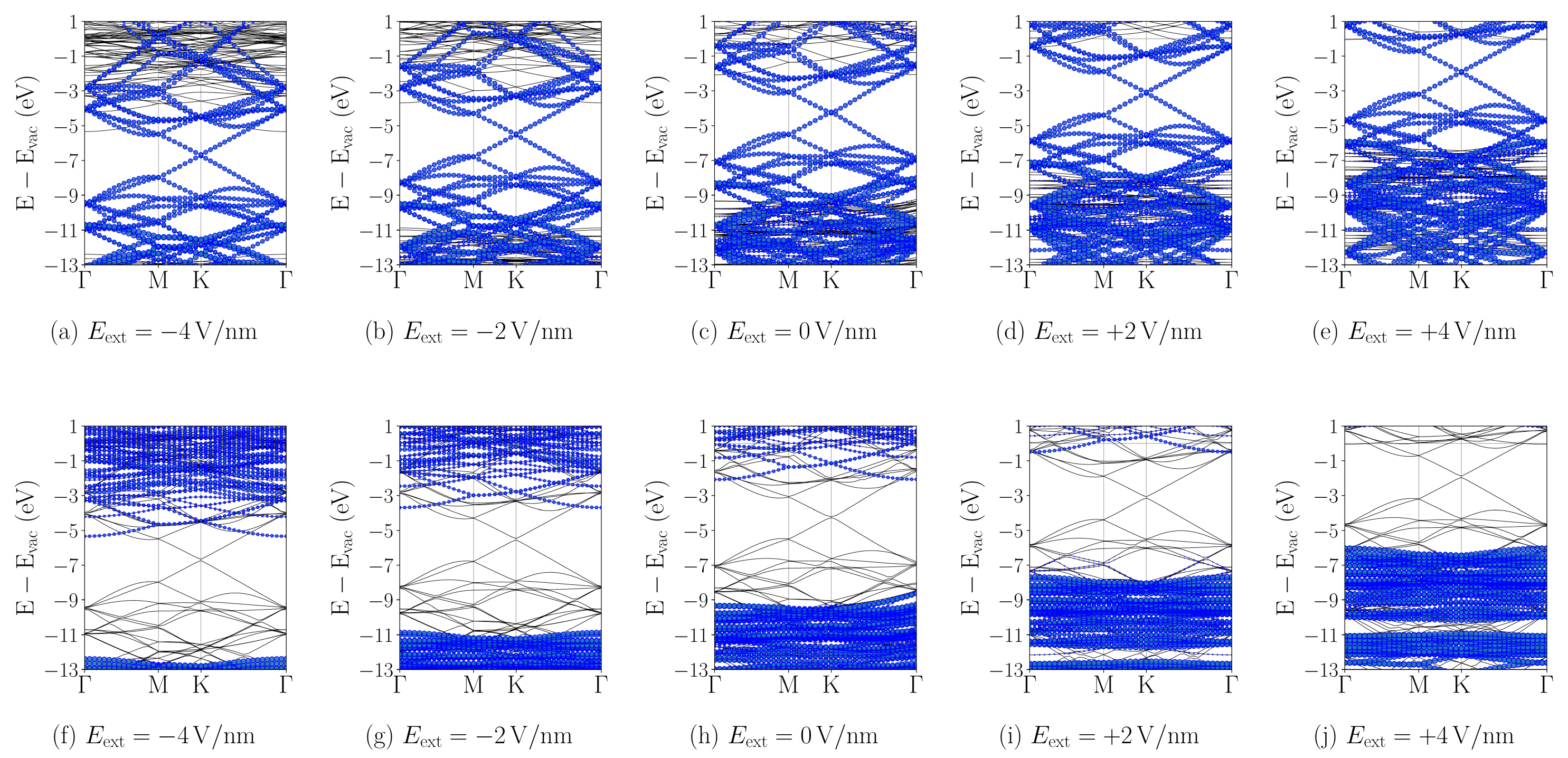}
    \caption{Electric-field dependence of the atom-projected band
    structure of Graphene/SiO$_2$ along $\Gamma$--$M$--$K$--$\Gamma$ path.
    The upper row, (a)--(e), shows the C contribution, and the lower
    row, (f)--(j), shows the combined Si/O contribution. From left
    to right, the columns correspond to
    $E_{\mathrm{ext}}=-4$, $-2$, $0$, $+2$, and
    $+4$~V\,nm$^{-1}$. Black lines represent the full band
    structure, and the sizes of the blue symbols encode the
    corresponding atomic projection weights. Energies are plotted
    relative to the vacuum reference used for each field calculation,
    $E-E_{\mathrm{vac}}$.}
    \label{fig:projected_bands}
\end{figure}

Having established the electronic characteristics of the heterostructure at zero field, we next examine their evolution under an external electric field applied perpendicular to the interface. Figure \ref{fig:projected_bands} presents the atom-projected band structures under perpendicular electric fields ranging from $-4$ to $+4$~V\,nm$^{-1}$. Results for additional field strengths are provided in the Supplemental Material. The carbon projections show that the graphene-derived Dirac-like bands remain identifiable throughout this interval, while the Si/O projections reveal changes in the energetic positions of the silica-derived states. Although the absolute band energies vary with the applied field, the relevant quantity for interfacial band alignment is the relative displacement between the electronic states associated with the two layers. Negative electric fields reduce the energy separation between the silica conduction-band edge and the graphene Dirac point, whereas positive fields reduce the separation between the Dirac point and the silica valence-band edge. These results demonstrate that the relative band alignment can be modified by the applied field while the characteristic electronic dispersions of the constituent layers remain largely identifiable.

To quantify the field-dependent alignment, we define the energy
separations between the silica-derived band edges and the graphene
Dirac point as

\begin{equation}
\label{eq:band_offsets}
\begin{aligned}
\Delta_{\mathrm{CB}} &= E_{\mathrm{CBM}}^{\mathrm{SiO_2}} - E_D, \\
\Delta_{\mathrm{VB}} &= E_D - E_{\mathrm{VBM}}^{\mathrm{SiO_2}}.
\end{aligned}
\end{equation}

Here, $E_{\mathrm{CBM}}^{\mathrm{SiO_2}}$ and $E_{\mathrm{VBM}}^{\mathrm{SiO_2}}$ are the conduction- and valence-band edges of silica, respectively, and $E_D$ is the graphene Dirac-point energy. All energies in Eq.~\eqref{eq:band_offsets} are evaluated at the same applied electric field, $E_{\mathrm{ext}}$.

For comparison with carrier injection barriers, we use the Fermi-referenced quantities

\begin{equation}
\label{eq:injection_barriers}
\begin{aligned}
\Phi_n &= E_{\mathrm{CBM}}^{\mathrm{SiO_2}} - E_F \\
       &= \Delta_{\mathrm{CB}} - (E_F-E_D), \\[2pt]
\Phi_p &= E_F - E_{\mathrm{VBM}}^{\mathrm{SiO_2}} \\
       &= \Delta_{\mathrm{VB}} + (E_F-E_D).
\end{aligned}
\end{equation}

The two sets of quantities coincide only in the
approximation $E_F\simeq E_D$. Although this
approximation is supported by the zero-field
calculation, it must be checked independently
for finite applied fields. The results in Fig.~4
correspond to the Dirac-referenced offsets defined
in Eq.~\eqref{eq:band_offsets}.

\begin{figure}[htbp]
\centering
\includegraphics[width=0.9\linewidth]{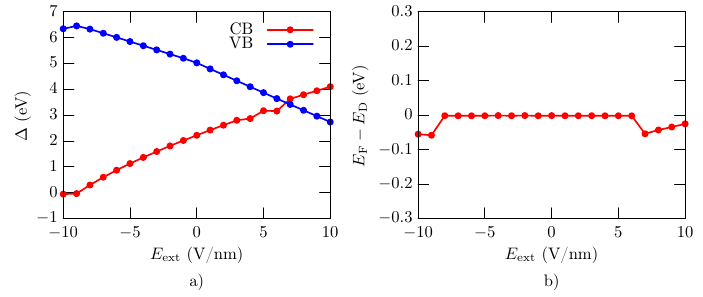}
\caption{Effect of an external electric field on the electronic energies of
graphene/SiO$_2$. The field is applied along the $\hat{z}$ direction defined
in Fig.~1, perpendicular to the layers. (a) Silica band-edge offsets relative
to the graphene Dirac-point energy $E_{\mathrm{D}}$. Red symbols denote
$\Delta_{\mathrm{CB}} = E_{\mathrm{CBM}}^{\mathrm{SiO_2}} - E_{\mathrm{D}}$,
and blue symbols denote
$\Delta_{\mathrm{VB}} = E_{\mathrm{D}} - E_{\mathrm{VBM}}^{\mathrm{SiO_2}}$.
(b) Fermi energy relative to the graphene Dirac point,
$E_{\mathrm{F}} - E_{\mathrm{D}}$.}
    \label{fig:band_offsets}
\end{figure}

Figure \ref{fig:band_offsets}(a) shows the evolution of the silica-derived
band offsets relative to the graphene Dirac point
under perpendicular electric fields ranging from
$-10$ to $+10$~V\,nm$^{-1}$. At zero field,
$\Delta_{\mathrm{CB}}=2.222$~eV and
$\Delta_{\mathrm{VB}}=5.027$~eV, indicating that
the silica conduction-band edge lies substantially
closer to the graphene Dirac point than the
valence-band edge. Negative electric fields
progressively reduce $\Delta_{\mathrm{CB}}$,
which becomes slightly negative at
$-9$~V\,nm$^{-1}$ and reaches
$-0.055$~eV at $-10$~V\,nm$^{-1}$.
Conversely, positive fields generally increase
the conduction-band offset while reducing the
valence-band offset. The two curves intersect
between $+6$ and $+7$~V\,nm$^{-1}$, with
linear interpolation yielding a crossing near
$+6.7$~V\,nm$^{-1}$. This crossover marks
a reversal in the relative energetic proximity
of the silica band edges to the graphene
Dirac point, rather than the disappearance
of an interfacial injection barrier.

To examine the corresponding Fermi-referenced
barriers, Fig. \ref{fig:band_offsets}(b) presents the field dependence
of $\delta_D=E_F-E_D$. The Fermi level remains
within approximately $2$~meV of the Dirac point
over the interval from $-8$ to
$+6$~V\,nm$^{-1}$, whereas larger deviations
occur at more extreme fields. In particular,
$\delta_D=-0.0551$~eV at
$-10$~V\,nm$^{-1}$. Accounting for this
displacement through Eq.~\eqref{eq:injection_barriers},
the electron injection barrier is
$\Phi_n=0.0221$~eV at
$-9$~V\,nm$^{-1}$ and decreases to a
nominal value of $-0.00034$~eV at
$-10$~V\,nm$^{-1}$. The latter value indicates
that the silica conduction-band edge approaches
the Fermi level to within approximately
$0.34$~meV. Such a small energy difference
cannot be regarded as evidence of a robust
negative barrier without additional convergence
tests. Nevertheless, the results indicate
that a sufficiently strong negative electric
field can drive the interface toward a
nearly barrier-free electron band alignment.
For positive fields, the relative ordering of
the Fermi-referenced electron and hole
band-edge separations reverses between
$+6$ and $+7$~V\,nm$^{-1}$. This crossover
characterizes their energetic alignment but
does not, by itself, establish efficient
carrier injection or Ohmic transport.

The field dependence also reveals changes
in the separation between the silica-derived
band edges. From Eq.~\eqref{eq:band_offsets},
this separation is given by
$E_g^{\mathrm{SiO_2}}=
\Delta_{\mathrm{CB}}+\Delta_{\mathrm{VB}}$,
which decreases from $7.249$~eV at zero
field to $6.288$~eV at
$-10$~V\,nm$^{-1}$. This variation indicates
that the response cannot be described
exclusively as a rigid displacement of the
silica bands relative to graphene. Although
the characteristic graphene-derived states
remain identifiable under the investigated
fields, the electronic response at the
largest field strengths requires particular
care in tracking the silica-derived band
edges. Overall, the results demonstrate
substantial electrostatic control of the
interfacial energy-level alignment in a
crystalline graphene--silica heterostructure,
providing a complementary mechanism to the
pronounced interfacial hybridization reported
for experimentally synthesized glaphene
\cite{Iyengar2025}.

\subsection{Charge Transfer}
\begin{figure}[htbp]
    \centering
    \includegraphics[width=\linewidth]{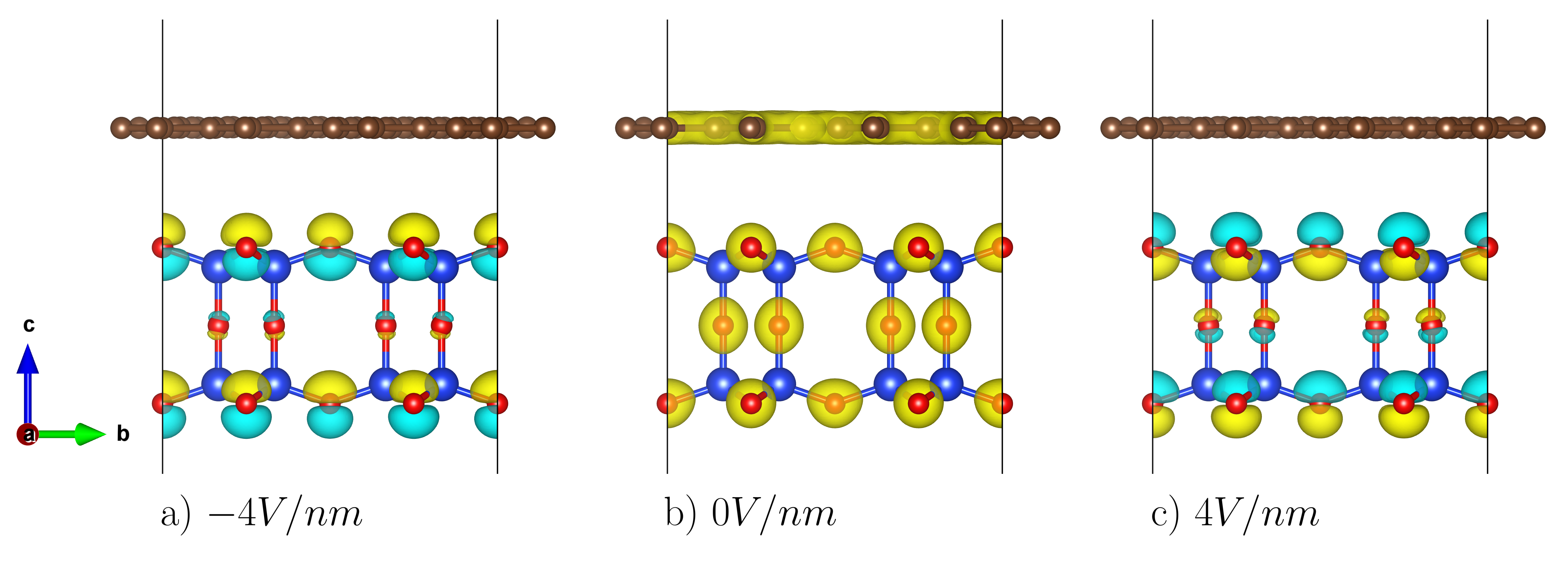}
    \caption{Electron density and field-induced redistribution in Graphene/SiO$_2$ under a perpendicular electric field $E_{\mathrm{ext}}$. (a)~Density difference $\delta\rho_E = \rho(0) - \rho(E_{\mathrm{ext}})$ at $-4~\mathrm{V\,nm^{-1}}$, showing electron depletion (yellow) and accumulation (cyan). (b)~Total electron density at $0~\mathrm{V\,nm^{-1}}$ (yellow). (c)~Density difference $\delta\rho_E$ at $+4~\mathrm{V\,nm^{-1}}$. C, Si, and O atoms are shown in brown, blue, and red, respectively. Isosurfaces are scaled independently per panel (see Table~\ref{tab:bader-campo} for quantitative charge transfer).}
    \label{fig:charge_transfer}
\end{figure}
The real-space charge-density visualizations in
Figure~\ref{fig:charge_transfer} complement the band-alignment
analysis by showing how the electronic distribution responds to
the perpendicular field. Panels (a) and (c) display the difference
between the zero-field density and the density under the applied
field,
\begin{equation}
    \delta\rho_E(\mathbf{r})=
    \rho(\mathbf{r};0)-\rho(\mathbf{r};E_{\mathrm{ext}}),
\label{eq:field_de2. Lista atualizada de referênciasnsity_difference}
\end{equation}
whereas panel (b) shows the total zero-field electron density.
With this subtraction convention, positive (yellow) lobes identify
regions depleted by the field and negative (cyan) lobes identify
regions of field-induced accumulation. The spatial redistribution of electronic charge around the oxygen atoms and along the Si–O framework is consistent with a field-dependent polarization of the silica bilayer.
The central panel provides structural context for the density distribution; it is not an interfacial density difference. Likewise, the
field-induced maps do not isolate electron donation between the
constituent layers, because polarization can redistribute density
within either layer without changing its integrated population.
This distinction is particularly relevant to Graphene/SiO$_2$, for which
Iyengar et al. identified both charge redistribution and
interfacial electronic coupling\cite{Iyengar2025}. Since the charge densities were obtained from separately relaxed geometries, these differences also include contributions associated with field-induced structural relaxation.

The integrated transfer is assessed using the Bader populations
reported in Table~\ref{tab:bader-campo}. We define
$T(E_{\mathrm{ext}})=N_{\mathrm{C}}^{\mathrm{iso}}(E_{\mathrm{ext}})
-N_{\mathrm{C}}^{\mathrm{het}}(E_{\mathrm{ext}})$, where the two
$N_{\mathrm{C}}$ quantities denote the total electron populations
assigned to carbon in isolated graphene and in the heterostructure,
respectively. The isolated and combined systems are compared at
the same field, so that $T>0$ denotes net electron donation from
graphene to silica. At zero field, the Bader analysis yields an estimated electron transfer of 0.122 electrons per simulation cell, corresponding to approximately 3.20 $\times$ 10 $^{-3}$ electrons per carbon atom. The direction of transfer agrees qualitatively with the graphene-to-silica donation reported by Iyengar et al.,\cite{Iyengar2025} although agreement in sign does not imply the same degree of hybridization or the same electronic spectrum.

\begin{table}[htbp]
    \centering
    \caption{Bader population estimate of electron transfer from
    graphene to silica as a function of perpendicular electric
    field. $T$ is the decrease in the total carbon electron
    population relative to isolated graphene at the same field;
    positive values denote graphene-to-silica transfer.
    Each simulation cell contains 38 carbon atoms, and $T/38$
    is the average donation per carbon atom. The relative change
    is $100[T(E_{\mathrm{ext}})-T(0)]/T(0)$.
    The displayed digits reproduce the population analysis and
    do not represent an estimated physical uncertainty.}
    \label{tab:bader-campo}
    \begin{tabular}{crrr}
        \toprule
        $E_{\mathrm{ext}}$ (V\,nm$^{-1}$) &
        $T$ (electrons/cell) & $T/38$ (electrons/C) & Change (\%) \\
        \midrule
        $-4$ & $0.149208$ & $0.003927$ & $+22.59$ \\
        $0$  & $0.121712$ & $0.003203$ & $0.00$   \\
        $+4$ & $0.094189$ & $0.002479$ & $-22.61$ \\
        \bottomrule
    \end{tabular}
\end{table}

A negative field of $-4$~V\,nm$^{-1}$ increases the estimated
donation by $22.59\%$, whereas $+4$~V\,nm$^{-1}$ decreases
it by $22.61\%$. Electron transfer remains directed from graphene
to silica at all three fields. The changes relative to zero field exhibit nearly equal magnitudes and opposite signs for the two field polarities, suggesting an approximately linear response within the sampled interval. These population differences
include the effects of the separately relaxed geometries and
should not be interpreted as a purely electronic response at
fixed atomic positions. Furthermore, Bader transfer measures
changes in integrated electron populations, rather than the
density of mobile carriers. Its field dependence supports
electrostatic control of the interface without, by itself,
demonstrating occupation of an extended silica conduction band
or the formation of an Ohmic contact.


\section{Conclusions}
In summary, we have investigated the structural and
electronic properties of a van der Waals heterostructure
composed of graphene and crystalline hexagonal bilayer
silica using first-principles calculations based on hybrid
density functional theory. The equilibrium configuration
exhibits an interlayer separation of approximately
3.3~\AA\ and a binding energy of $-32$~meV per carbon
atom, consistent with weak interlayer coupling.
The characteristic electronic states of both constituents
are largely preserved, with graphene retaining its
Dirac-like dispersion and the silica-derived band edges
maintaining an energy separation of approximately
7.25~eV at zero field.

Our results demonstrate that a perpendicular electric
field provides substantial control over the interfacial
band alignment and the corresponding carrier injection
barriers. Negative fields progressively lower the
electron injection barrier, which approaches zero at
$-10$~V\,nm$^{-1}$, indicating a nearly barrier-free
energetic alignment. Conversely, positive fields reduce
the hole injection barrier, leading to a reversal in
the relative magnitudes of the electron and hole
barriers near $+6.6$~V\,nm$^{-1}$. The applied field
also modifies the separation between the silica-derived
band edges, demonstrating that the electronic response
extends beyond a simple rigid displacement of the bands.
Charge-density and Bader analyses further reveal
field-induced interfacial polarization, accompanied by
enhanced electron transfer from graphene to silica
under negative fields and reduced transfer under
positive fields.

These findings establish the graphene--bilayer silica
interface as a system in which substantial electrostatic
modulation of electronic energy levels can be achieved
while largely preserving the characteristic states
of its constituent layers. Unlike the pronounced
interfacial hybridization reported for experimentally
synthesized glaphene, the present crystalline
heterostructure exhibits a response characterized
primarily by field-dependent band alignment and
polarization. Although the near-zero electron
injection barrier suggests a favorable energetic
condition for carrier transfer, establishing Ohmic
transport requires an explicit assessment of
interfacial electronic transmission. Our results
thus provide a microscopic basis for investigating
electrostatic control of carrier injection
at graphene interfaces incorporating ultrathin
insulating oxides.

\section{Acknowledgments}
This work was supported by the Brazilian funding agencies CNPq and CAPES, as well as the INCT Nanocarbon and 2D Materials (Grant No. 408649/2024-0). R.B.P. acknowledges financial support from the Fundação de Amparo à Pesquisa do Estado de Goiás (FAPEG, Grant No. 202510267001608), and G.P. thanks the INCT Nanocarbon and 2D Materials for a postdoctoral fellowship (Grant No. 150078/2026-9). The authors also gratefully acknowledge the computational resources and computing time provided by CENAPAD-SP, Cluster Euler CEPID/CeMEAI, LaMCAD/UFG, and the National Laboratory for Scientific Computing (LNCC/MCTI) through the SDumont supercomputer. In addition, the authors acknowledge the use of advanced language models for their assistance in English-language editing, grammar revision, and text refinement.

\bibliography{references}

\newpage

\rule{0.05in}{1.75in}%
\begin{minipage}[b][1.75in]{3.25in}
  \sffamily
  \frenchspacing

  \centering
	\includegraphics[width=\linewidth, height=1.75in, keepaspectratio]{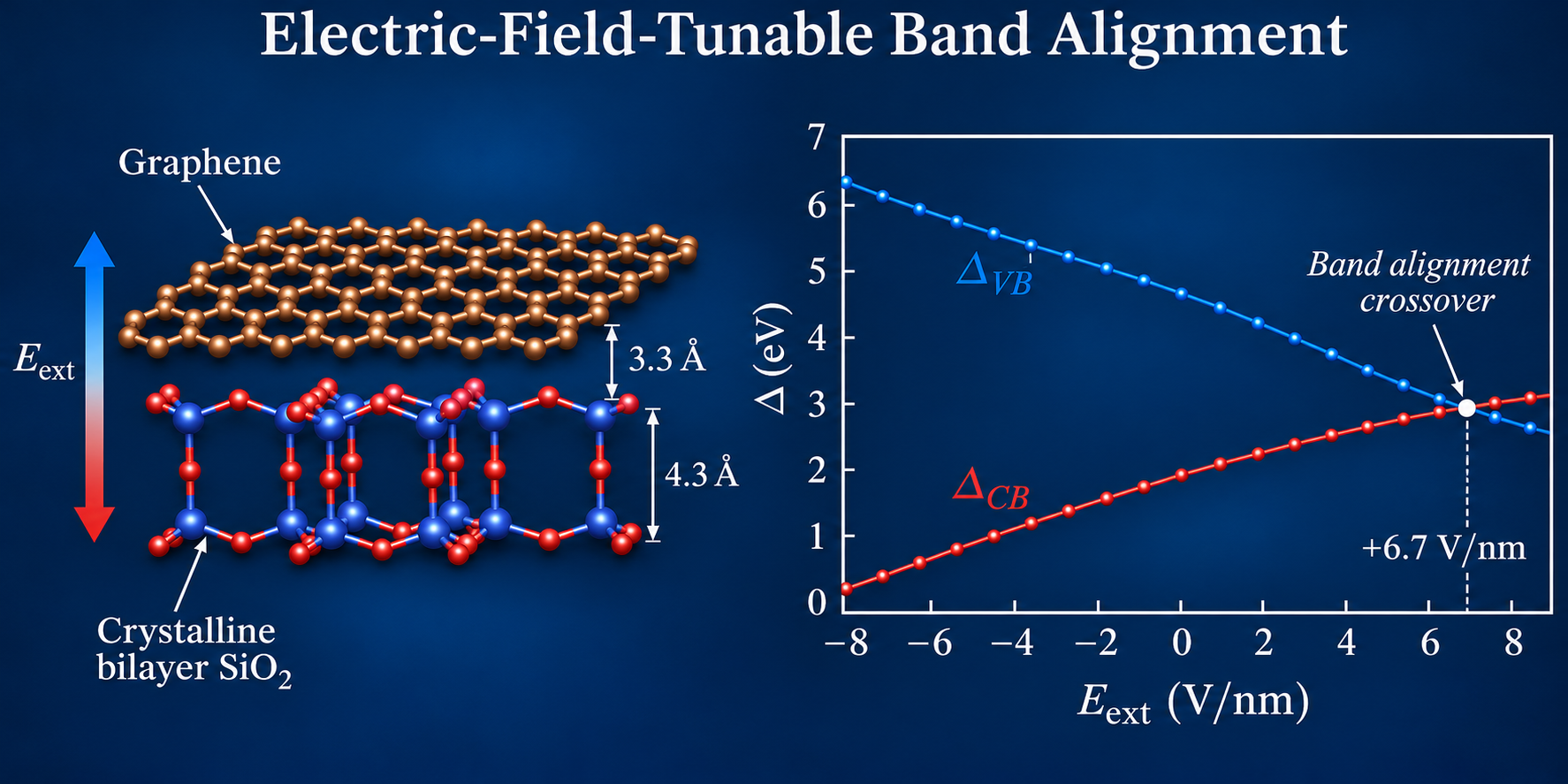}
	\label{TOC}

\end{minipage}%
\rule{0.05in}{1.75in}

\end{document}